\documentclass{aa}  
\usepackage{chemfig}
\usepackage{graphicx}
\usepackage{txfonts}
\usepackage{lipsum}
\usepackage{hyperref}
\usepackage{subcaption}         
\usepackage{lscape}             
\usepackage{microtype}
\usepackage{multirow}

\usepackage{placeins}           
\usepackage[dvipsnames]{xcolor}
\usepackage{hyperref}
\hypersetup{colorlinks=True, linkcolor=RubineRed, citecolor=RoyalBlue}
\defcitealias{Palicio2023}{P23}
\newcommand{\cielo}{{\small CIELO}}
\newcommand{\reff}{\rm R_{\rm eff}}
\newcommand{\Msun}{\rm M_{\sun}}
\newcommand{\cheap}{{\sc C}h{\sc EAP}}
\begin{document}

   \title{Tidally induced chemical loops during interactions and mergers}


%
%
%
   \author{Francisco Jara-Ferreira \inst{1}\corrauth{fujara@uc.cl}        
        \and Patricia B. Tissera\inst{1,2}
        \and Emanuel Sillero\inst{1} }

   \institute{Instituto de Astrofísica, Pontificia Universidad Católica de Chile. Av. Vicuña Mackenna 4860, Santiago, Chile
   \and Centro de Astro-Ingeniería, Pontificia Universidad Católica de Chile. Av. Vicuña Mackenna 4860, Santiago, Chile}

   \date{\today}

 
  \abstract
{Gas-rich galaxy mergers strongly influence galactic chemical evolution by driving gas inflows, triggering starbursts, and redistributing heavy elements. Consequently, stellar populations retain chemical signatures that encode their star formation, enrichment, and interaction histories.}
{We investigate the chemical fingerprints of galaxy interactions in simulated galaxies and assess their dependence on different SNIa delay-time distribution (DTD) models.}
{We analyse a set of pre-prepared simulations performed with {\sc P-Gadget3}, considering two initial configurations: an isolated disc galaxy and a major merger between two equal-mass, co-rotating, coplanar disc galaxies. Each configuration was evolved adopting four different SNIa DTD models: single-degenerate (SD), double-degenerate (DD), bimodal (BM), and power-law (PL). We follow the evolution of stellar populations in the [Fe/H]--[O/Fe] plane to identify interaction-driven chemical features.}
{We identify a characteristic merger-driven evolutionary track in the [Fe/H]--[O/Fe] plane, marked by the formation of a weak loop during the interaction phase, followed by a more pronounced loop associated with subsequent intermittent star formation. Both features arise from tidally induced gas inflows and enhancement of star formation, with the coalescence further contributing to the second loop formation. The SD and DD DTD models produce stronger variation in $\alpha$-element abundances, resulting in evolutionary tracks that span a wider range of chemical abundances and a clearer distinction between the two loops. In contrast, the BM and PL models exhibit a weaker chemical response, making these features more superposed. We further tried to reproduce the simulated abundance tracks with the analytical model \cheap. Our preliminary results demonstrate its potential to recover merger-induced chemical signatures, providing a framework for identifying chemical fossil records of past merger events.}
{Merger-induced loops break the monotonic age--metallicity relation commonly assumed to infer stellar radial migration from present-day chemical abundances. Consequently, interaction-driven chemical signatures can mimic or mask genuine radial migration in galaxies with a recent merger history.}


   \maketitle

\section{Introduction}
\label{sec:1}
In the current concordance cosmological paradigm, galaxies assemble via mergers and accretion, interacting with their environment. The evolution of their properties, such as morphology, size, and chemical abundances, is strongly linked to their assembly path \citep{Tinsley1980,MoMaoWhite1998}. The impact of mergers has been long studied, but there are still many aspects to be unveiled.

In particular, major mergers profoundly alter the structure, kinematics, and star formation histories of the involved galaxies as shown by observations \citep[e.g][]{Lambas2003,Davison2021} and simulations \citep[e.g.][]{Barnes1991, Moreno2019}, and the chemical patterns of the interstellar medium (ISM) and the stellar populations \citep[e.g][]{Tinsley1980}. Through gravitational torques, major mergers can efficiently funnel gas into central regions, redistributing mass and angular momentum \citep{Barnes1996, Tissera2000, Matteo2008}. These gas inflows lead to central star-forming regions with elevated star formation rates (SFRs), sometimes via bar formation \citep{Barnes1991, Mihos1994, Springel2005a, Hopkins2008, Perez2011}. Numerical simulations have extensively studied the triggering of gas inflows and star formation during these events. \citet{Sparre2016} showed that major mergers drive starburst events with notably short gas depletion timescales. Similarly, \citet{Cenci2024} showed that gas compaction within the central regions during mergers plays a pivotal role in igniting these starbursts, emphasising the critical link between gas dynamics and enhanced star formation activity. These studies reaffirm the importance of merger-driven inflows in fuelling starbursts and shaping the stellar content of galaxies. 

Beyond their impact on star formation, mergers also reshape the structural properties of galaxies. Morphological transformations, often from disc to spheroid-dominated systems, are common outcomes of such interactions \citep{Toomre1972, Naab2003, Bournaud2005}. Mergers with mass ratios exceeding 1:10 are particularly effective in driving this morphological evolution \citep{Martin2018}. 

At the same time, the redistribution of the ISM and the stellar populations during mergers modifies the internal chemical structure of galaxies \citep[e.g.][]{Perez2011,Tissera2016, Sillero2017}. Observational and numerical studies show that inflows of metal-poor gas dilute central metallicities, producing flatter or even inverted metallicity gradients during early merger stages \citep[e.g.][]{Kewley2006a, Ellison2013, Rupke2010, Tissera2016b, Patton2020}. The extent of this chemical mixing depends on the dynamics of the mergers, the efficiency of gas mixing, the action of external gas inflows and the impact of feedback \citep[e.g.][]{Hemler2021, Sharda2024, Tapia2025, Sun2025}. Recent resolved observations results have shown the complexity of chemical evolution during galaxy mergers and interactions \citep{pan2025,garaysolis2026}. There are still many aspects to understand of the impact of mergers and the regulation of the star formation activity, and chemical abundances can store fossil records to contribute to disentangle their effects.

Previous numerical simulations have shown that interactions and mergers contribute to regulate the star formation activity \citep{ Bustamante2018, Moreno2019}. As stars of different masses evolve, eject chemical elements into the ISM from which new stars are born. In this way, they imprint chemical patterns on the stellar populations \citep{Tinsley1980}.
Massive stars which end as core-collapse supernovae (SNII) dominates the chemical enrichment at early stages of galactic evolution, being main producers of $\alpha$-elements in the ISM (i.e. O, Ne, Mg, Si, S and Ca). SNII are associated with massive stars (${\rm{M}}>8\:{\rm{M}}_\odot$) with a lifetimes of a few $10^{6}$ yr \citep{Woosley1995}. Type Ia supernovae (SNIa) are the dominant source of iron in galaxies \citep{greggio1983,Matteucci1986,Nomoto1997}. As the stellar population ages, SNIa begin to contribute significant amounts of iron, gradually decreasing the [O/Fe] ratio \citep{Maoz2010,Kobayashi2020}, requiring about 2 Gyr, depending on the adopted Delay Time Distribution (DTD), to imprint distinct chemical features \citep{matteucci2001}. In addition, asymptotic giant branch (AGB) stars contribute to the chemical enrichment of the ISM on intermediate and long timescales. Through stellar winds and thermal pulses, AGB stars are important sources of elements such as C and N, as well as several elements produced through slow neutron-capture processes (s-process) \citep{Karakas2010}. The combined action of galaxy formation and stellar evolution produce a characteristic distribution in the [$\alpha$/Fe]--[Fe/H] plane, known as the "knee". The particular features of the [$\alpha$/Fe]--[Fe/H] plane depend on the SFR activity, the initial mass function, and the relative contributions and timescales of SNII, SNIa, and AGB enrichment.

Additionally, previous studies have shown that episodes of gas infall can imprint features on the [$\alpha$/Fe]--[Fe/H]. In particular, late infall events tend to produce a chemical overlap among low-$\alpha$ stellar populations. This feature appears as a loop in the [$\alpha$/Fe]–[Fe/H] plane \citep{Calura2009, spitoni2019,palla2020}. The formation of this loop has been attributed to the interplay between the dilution of the gas metallicity caused by low-metallicity gas infall episodes, the subsequent chemical enrichment from SNII and, at later times, SNIa \citep{Palicio2023}. Hence, the progenitor systems of SNIa play a critical role, since different DTDs could imprint different features. However, there is still large uncertainty regarding the DTDs. Variations in DTDs can lead to markedly different evolutionary tracks in abundance space, especially in merger-driven environments where star formation is enhanced and chemical elements and stellar populations mixed.

In this work, we investigate the chemical evolution of stellar populations using a suite of four pre-prepared hydrodynamical simulations of merging galaxies and their isolated counterparts. The simulations were performed with a modified version of {\sc P-Gadget3} \citep{Springel2005}, which incorporates chemical enrichment by SNII, SNIa, and AGB stars, as well as energy feedback from both SNII and SNIa \citep[Sillero in prep.]{Tissera2025}. 

To investigate the role of SNIa enrichment timescales in shaping the chemical abundance patterns of stellar populations, we evolve these initial conditions (ICs) adopting four different DTD models. Specifically, we adopt the models of \citet{matteucci2001}, \citet{Greggio2005}, \citet{Mannucci2006}, and \citet{Totani2008}, which we refer to as SD, DD, BM, and PL, respectively. 

Our main goal is to understand how galaxy interactions and mergers shape the distribution of stellar populations in the [$\alpha$/Fe]--[Fe/H] plane. We focus particularly on the emergence of chemical loops identified in the stellar populations, exploring the physical mechanisms responsible for their formation and the extent to which their characteristics depend on the adopted DTD. Furthermore, we compare our numerical results to the predictions of analytical model \cheap~\citet{Palicio2023} (hereafter \citetalias{Palicio2023}).

The paper is organised as follows. Section \ref{sec:2} presents the numerical simulations, including the ICs, subgrid physics, and the definitions adopted to characterise the merger times and star formation histories. Section \ref{sec:3} examines the evolution of the chemical abundances and the emergence of characteristic chemical paths in mono-age stellar populations of the merger event. In Section \ref{sec:4}, we test an analytical chemical evolution model against our simulations, assessing its ability to reproduce the main features of the resulting chemical abundance patterns. In Section \ref{sec:5} we discuss the implications of our findings. Finally, Section \ref{sec:conclusions} summarises our main findings and conclusions.

\section{Numerical simulations}
\label{sec:2}

We followed pre-prepared merger events of equal-mass galaxies, which allow us to describe in detail the interaction-driven effects on the star formation activity and chemical abundances of the systems. To analyse the merger impact on the chemical distribution in the stellar populations, we also run a simulation of the same galaxy in an isolated configuration, which serves as a control sample. The direct comparison between the isolated galaxy and the merger events provides a baseline to discern whether the outcomes detected during mergers are intrinsic to the merging process or merely reflect the underlying properties of the simulated galaxies.

\subsection{Initial conditions}
\label{sec:2.1}

We adopted the ICs from \citet{Perez2011,Perez2013}. The IC of the isolated galaxy is also used to construct the merger ICs. The galaxy is modelled as an assembly of dark matter (DM), gas, and stellar disc and bulge components, represented by $2\times10^5$, $1\times10^5$, $6\times10^4$, and $4\times10^4$ particles, respectively. The stellar components in the bulge and disc are exclusively included to model the gravitational potential and we only follow the chemical evolution of the gas component and the stars formed from it. The adopted gravitational softening lengths are $\epsilon_{\rm{gas}}=0.16$\ kpc, $\epsilon_{\rm{DM}}=0.32$\ kpc and $\epsilon_{\star}=0.16$\ kpc for gas, DM and stars. The gas mass resolution is $\rm{m_{\rm gas}} = 2\times10^{5}$ M$_{\odot}$, with an initial gas fraction of $f^{i}_{\rm gas}=0.5$. The initial gas composition is primordial, with hydrogen and helium mass fractions of $X=0.75$ and $Y=0.25$, respectively. Hence, the initial metallicity defined as the abundance of more heavy elements is $Z=0$.

The merger scenario consists of two identical isolated galaxies. They are initially separated by $\sim280$ kpc with a relative velocity of $\sim100$ km s$^{-1}$, and placed on a coplanar, co-rotating orbit. The simulations evolved for approximately 4.2 Gyr with a time cadence of 5 Myr.

\subsection{Subgrid physics}
\label{sec:2.2}
The simulations were performed using an updated version of the {\sc P-Gadget3} code \citep{Springel2005}, which includes the multiphase model for the ISM and the supernovae (SN) feedback scheme of \citet{Scannapieco2005}. We adopt the updated chemical model developed for the \cielo~ project \citep{Tissera2025} and already applied to the study of different aspects of galaxy formation \citep[e.g][]{Rodriguez2022,Gonzalez-Jara2025,Tapia2025}. The current implementation accounts for the metal-dependent cooling rates presented in \citet[Sillero in prep.]{Wiersma2009}. Star formation is determined by thresholds for the gas temperature at $15000$ K and gas density of $0.78$ cm$^{-3}$, with a star formation efficiency (SFE) of $\eta_{\rm SF}=0.02$. Gas particles that satisfy these thresholds are stochastically converted into stars, with each gas particle capable of forming two independent new stellar particles, representing two distinct generations of single stellar populations (SSP). The adopted IMF is \citet{Salpeter1955}, with lower and upper mass cut-offs of $0.1$ M$_\odot$ and $120$ M$_\odot$, respectively.

The chemical enrichment is driven by SNII, SNIa and AGB stars. The code tracks $22$ isotopes including \chemfig{^{12}C}, \chemfig{^{16}O}, \chemfig{^{24}Mg}, \chemfig{^{28} Si}, \chemfig{^{56}Fe}, \chemfig{^{14}N}, \chemfig{^{20}Ne}, \chemfig{^{32}S}. The lifetimes of massive stars that end up their evolution as SNII are determined using the metallicity-dependent model of \citet{Raiteri1996}. The production of elements expelled by these SN events is computed using the nucleosynthesis yields of \citet{Nomoto2013}. For SNIa, we adopted four different DTD models as described below, while elemental yields are taken from W7 model of \citet{Iwamoto1999}. Chemical enrichment from AGB stars is implemented following the model of \citet{Karakas2010}, which provides yields as functions of stellar age and metallicity.

Both isolated and merger configurations were executed varying the DTD model of a SNIa progenitor scenario. The adopted DTDs are the following: (i) The single-degenerated model \citep[SD;][]{matteucci2001}, which describes a scenario where a white dwarf (WD) star in a close binary system accretes matter from a non-degenerate companion star until it approaches the Chandrasekhar limit, undergoing a thermonuclear explosion; (ii) The double-degenerated model \citep[DD;][]{Greggio2005}, which depicts a scenario where the explosion occurs due to the merger of two WDs in a binary system. The system loses orbital energy through gravitational wave radiation, causing the WDs to spiral inward and merge. Eventually, the total mass of the two WDs exceeds the Chandrasekhar limit, triggering a thermonuclear explosion; (iii) The two stellar population model \citep[Bimodal;][]{Mannucci2006}, referred to as BM in this work. It describes a situation in which SNIa arise from two distinct populations of progenitor systems, with different characteristic delay times. A ``prompt'' component, which arises from progenitors with short delay times and is associated with young stellar populations, and a ``delayed'' component, which arises from progenitors with long delay times and is associated with older stellar populations. This model was developed to explain observations of SNIa rates in different types of galaxies and environments; (iv) A power law model (then referred to as PL in this work) of the form $\rm{DTD} \sim t^{-1}$ \citep{Totani2008}, derived using the observed redshift distribution of SNIa from the Subaru/XMM-Newton Deep Survey \citep[SXDS;][]{Furusawa2008}.

In the adopted multiphase feedback model, the total energy released by SN events is distributed equally between the cold and hot phases. Density and temperature thresholds are used to determine the cold, dense phase from the hot, diffuse phase surrounding a given stellar population. In the hot phase, the deposited energy is thermalised instantaneously. In the cold phase, $20\%$ of the injected energy is thermalised immediately, while the remaining fraction is stored until the accumulated energy is sufficient to increase the entropy of the cold gas particles to that of their neighbouring hot particles. At that point, that gas is promoted from the cold to the hot phase. Through this mechanism, the energy transfer from SN explosions to ISM is self-regulated, allowing the coexistence of gas clouds in both phases and exchange material between them. This SN feedback model successfully triggers mass-loaded galactic winds that naturally adapt to the depth of the gravitational potential where star formation occurs \citep{Scannapieco2008}.
 
The chemical elements released by SN events are distributed $70\%$ in the cold and $30\%$ in the hot phases surrounding the source. Regarding AGBs, all the chemical elements are injected into the surrounding cold phase. Adopting different DTD models changes the temporal distribution of the energy and chemical elements by SNIa events. This, in turn, affects the physical conditions of the ISM and hence the star formation activity, and leaves imprints on the chemical abundance distributions.

\subsection{Main definitions}
\label{2.3}
\subsubsection{Merger times}
\label{sec:2.3.1}

\begin{figure}
\begin{center}
\includegraphics[width=\columnwidth]{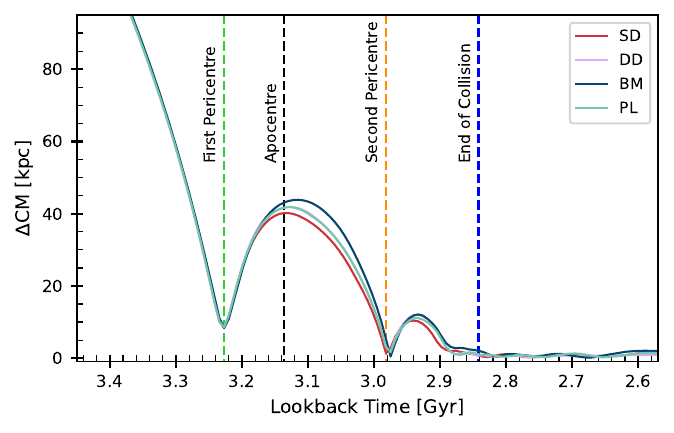}
\caption{Time evolution of the separation between the centres of mass ($\Delta\mathrm{CM}$) of the two merging galaxies for all simulation runs, each adopting a different DTD model for SNIa. The vertical dashed lines mark the key dynamical stages of the merger: the first pericentric passage (green), the apocentric passage (black), the second pericentric passage (orange), and the final coalescence, defined as the collision time (blue). The $\Delta\mathrm{CM}$ evolution is nearly identical across all runs, with minor differences attributable to variations in the SNIa energy release as a function of the adopted DTD, which marginally affect the gas distribution and hence the positions of the centres of mass.}
\label{fig:mergertimes}
\end{center}
\end{figure}

To follow the chemical evolution of the stellar populations throughout the interaction phase, we define a set of characteristic times along the merger sequence. These merger times were selected by following the evolution of the distance between the centres of mass ($\Delta\rm{CM}$) of the two interacting galaxies. In Fig.~\ref{fig:mergertimes}, we display the $\Delta\rm{CM}$ as a function of the lookback time $t_{\mathrm{lb}}$, for all DTD variants of our merger scenario. 

\begin{figure}[htbp]
\begin{center}
\includegraphics[width=\columnwidth]{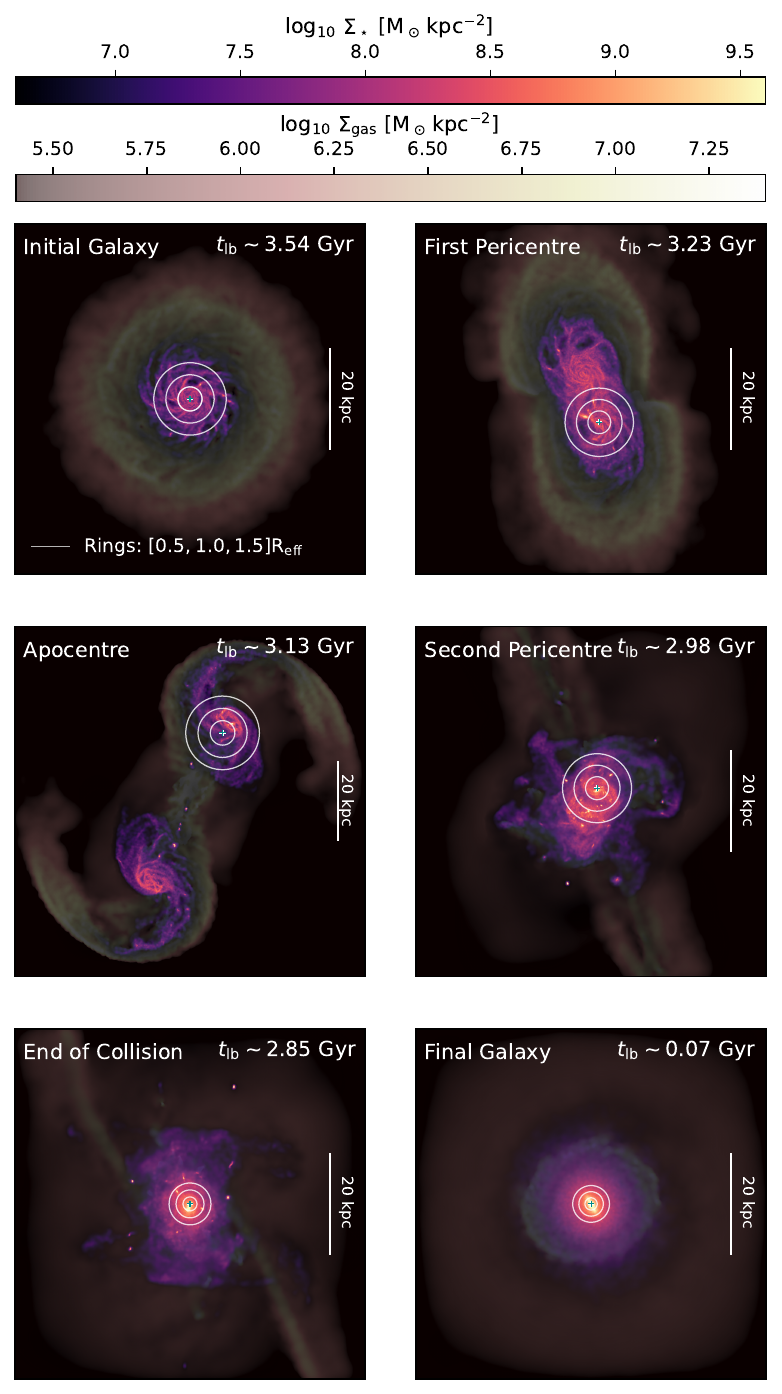}
\caption{Face-on density maps from our SD merger simulation, showing the evolution of the stellar (purple--yellow) and gas (tan--white) surface density from first infall through coalescence. Panels span the initial galaxy ($t_{\mathrm{lb}} \sim 3.54$~Gyr) through the first pericentre ($t_{\mathrm{lb}} \sim 3.23$~Gyr), the apocentre ($t_{\mathrm{lb}} \sim 3.13$~Gyr), the second pericentre ($t_{\mathrm{lb}} \sim2.98$~Gyr), the end of collision ($t_{\mathrm{lb}} \sim 2.85$~Gyr), and the relaxed final Galaxy ($t_{\mathrm{lb}} \sim 0.07$~Gyr). Tidal tails, bridges, and induced central starbursts develop through the pericentric passages, before the system settles into a compact, centrally concentrated remnant. White circles mark $0.5$, $1.0$, and $1.5$ $\reff$ around each galactic centre (cyan cross). The scale bar indicates 20~kpc, and all panels show a window of 70~kpc, except for the apocentre panel, which spans 80~kpc for better visualisation.}
\label{fig:merger}
\end{center}
\end{figure}

We identified a first pericentric passage with a separation of $\sim 8.5$ kpc at $t_{\mathrm{lb}}\sim 3.23$ Gyr, followed by an apocentric passage with a separation of $\sim 41.8$ kpc at $t_{\mathrm{lb}}\sim 3.13$ Gyr. A second pericentric passage occurs with a separation of $\sim 1.5$ kpc at $t_{\mathrm{lb}}\sim 2.98$ Gyr. Finally, we define the collision time at $t_{\mathrm{lb}}\sim 2.85$ Gyr, when the two galaxies effectively share the same centre of mass. As shown in Fig.~\ref{fig:mergertimes}, the time evolution of $\Delta\rm{CM}$ is nearly identical across all runs, independently of the adopted DTD. There are minor differences that could be caused by the impact of the SNIa feedback. The DTD changes the release of energy by SNIa and this cause a difference in the gas distribution and also in SF activity (Section \ref{sec:3.1}), which slightly affects the position of the centres of mass. In Fig. \ref{fig:merger} we display the 2D projections of the mass-weighted stellar and gas density across the merger event. We use the simulation with the SD DTD as a representative case to illustrate the main dynamical stages that we identify as critical to the merger evolution.

\subsubsection{The star formation histories}
\label{sec:2.3.2}

To perform a quantitative analysis of the impact of the merger event, we defined three regions of interest based on the stellar half-mass radius, $\reff$. Three concentric spherical shells were defined to probe the inner ($[0.0, 0.5]\,\reff$), intermediate ($[0.5, 1.0]\,\reff$), and outer ($[1.0, 1.5]\,\reff$) regions of the galaxy. These regions of interests are highlighted with white circles in Fig. \ref{fig:merger}. For each region, we followed the evolution in time of the SFR and stellar chemical abundances for all DTD versions of the merging system and its isolated counterpart.

The SFR was computed by summing the mass of all stellar particles formed between consecutive snapshots in each region of interest and dividing by the corresponding time interval of 5~Myr. In the case of the merger, the SFR was calculated for each individual member while they are separated and later, considering the combined systems.

The new born stellar populations inherit the chemical composition of the gas from which they form. Therefore, the impact of galaxy interactions on chemical evolution could be traced by the chemical abundances of stellar populations as a function of their age. The relative abundance of two chemical elements, X and Y, is defined by adopting the usual definition, $[\rm{X}/\rm{Y}] \equiv \log(\rm{N}_{\rm{X}}/\rm{N}_{\rm{Y}}) - \log(\rm{N}_{\rm{X}}/\rm{N}_{\rm{Y}})_\odot$.

\section{Results}
\label{sec:3}

\subsection{Behaviour of star formation activity}
\label{sec:3.1}

\begin{figure*}
\begin{center}
\includegraphics[width=\textwidth]{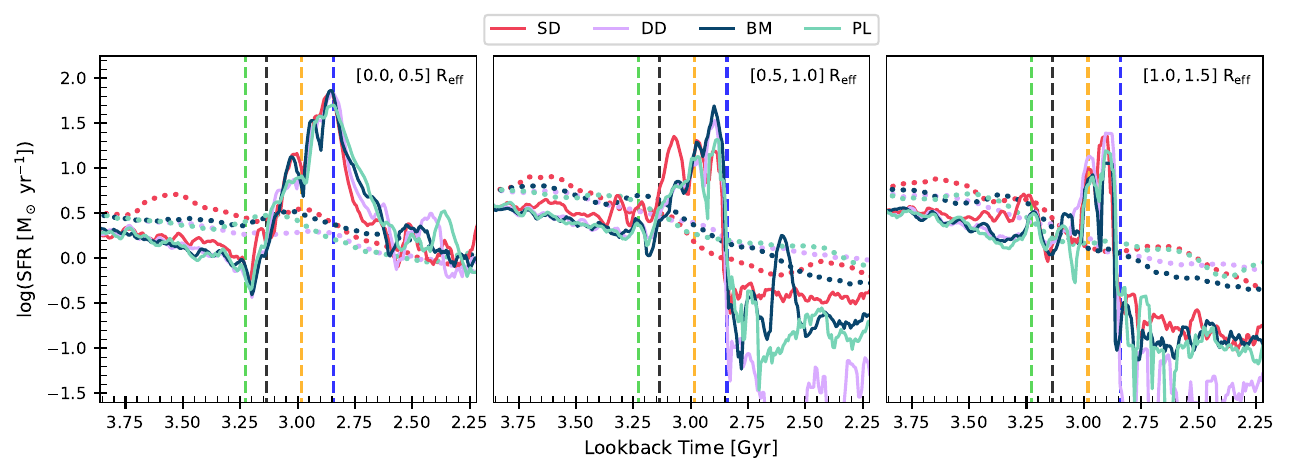}
\caption{Star formation history (SFH) of the four simulated merger events (solid lines) and the isolated counterparts (dotted lines). The panels, from left to right, show the SFH for the inner, intermediate and outer regions. The four experiments are shown with colours according to the upper label. The key merger times are indicated with vertical dashed lines, colour-coded as in Fig.~\ref{fig:mergertimes}.}
\label{fig:sfh}
\end{center}
\end{figure*}

We analysed the SFR histories (SFHs) in each defined region to disentangle the impact of the merger. Direct comparison with the SFHs of the isolated counterpart provides insight into the specific interaction effects. Fig.~\ref{fig:sfh} displays the SFHs for the four DTD versions of both isolated and merger simulations, in the three defined regions. The time interval displayed in Fig. \ref{fig:sfh} spans a $t_{\mathrm{lb}}$ window from $\sim3.86$ Gyr to $\sim2.22$ Gyr, focusing on the merger episode. To enhance the visualisation, a moving median filter was applied, smoothing the curves by using time bins that encompass $3\%$ of the total data. 

The SFHs of the isolated galaxy are characterised by a high SF activity at early times, with a steady decrease at later times. From Fig.~\ref{fig:sfh}, we can see that the DTD model plays a secondary role in shaping the SFR of the isolated galaxy, since all follow a similar overall trend with minor differences. The version run with the SD model (dotted red line) exhibits a higher SF peak at early times compared to the other versions; at $t_{\mathrm{lb}}\sim3.5$ Gyr, SD, DD, BM and PL versions exhibit a SFR of $\sim5.2$ $\Msun$ yr$^{-1}$, $\sim2.5$ $\Msun$ yr$^{-1}$, $\sim2.7$ $\Msun$ yr$^{-1}$ and $\sim2.4$ $\Msun$ yr$^{-1}$, respectively. In addition, the intermediate and outer regions exhibit initially higher SFRs than the inner region, but also experience a steeper decline in SF activity over time. From $t_{\mathrm{lb}}\sim3.5$ Gyr to $t_{\mathrm{lb}}\sim2.4$ Gyr, the median SFR, averaged over all DTD models, decreases from $\sim2.5$ to $\sim0.9$ $\Msun$ yr$^{-1}$ in the inner region, from $\sim5.2$ to $\sim1.0$ $\Msun$ yr$^{-1}$ in the intermediate region, and from $\sim4.8$ to $\sim0.7$ $\Msun$ yr$^{-1}$ in the outer region. The SFR decreases by $\sim64\%$, $\sim81\%$, and $\sim85\%$ in the inner, intermediate, and outer regions, respectively. This radial dependence suggests a more rapid exhaustion of the SF gas reservoir at larger radii, while the inner region is able to sustain star formation over longer timescales, possibly aided by the inward redistribution of gas through secular processes \citep{Kormendy2004K,Sellwood2014}.

In the three radial intervals analysed, the SFH show an increase of activity during the interaction and merger (solid lines in Fig. \ref{fig:sfh}). The pericentre passages temporarily are related with a decrease of star formation activity due to gas turbulence, which disrupt the star forming regions \citep{Hopkins2011}, while during apocentre and collision time, there is a clear enhancement star formation activity. During the interaction, starbursts are triggered by gas redistribution and compression driven by induced tidal torques \citep[see also][]{Tissera2000, Perez2011,Sillero2017, Moreno2019}.

The most intense starburst occurs at the collision time, around $t_{\mathrm{lb}}\sim2.85$ Gyr, in all radial intervals. While the overall trends are similar across all DTD models, some differences emerge. For instance, the BM and PL models (blue and light green solid lines) sustain slightly higher SFRs in the inner region after the merger compared to the SD and DD versions (red and lilac solid lines). Between $\sim2.85$ and $\sim2.65$ Gyr, the median inner SFR in BM and PL versions is $\sim9.7$ $\Msun$ yr$^{-1}$ and $\sim12.1$ $\Msun$ yr$^{-1}$, respectively, while in the SD and DD versions is $\sim4.0$ $\Msun$ yr$^{-1}$ and $\sim6.3$ $\Msun$ yr$^{-1}$, respectively. These differences arise from the distinct temporal energy release profiles associated with each DTD prescription.

As expected, there is a clear difference of SFHs between the merger and their isolated counterparts. In Table~\ref{tab:mass_fractions}, we report the stellar mass fraction formed within $1.5\reff$ at each key merger time for all analysed DTD models. We also list the corresponding mass fractions at the same epochs for the isolated counterparts. In the merger scenarios, we find that the bulk of the stellar mass is assembled during the interaction phase, increasing from approximately $36\%$ at the beginning of the interaction to $81\%$ of the final stellar mass at its end for the SD model, for example. There are variations among the different DTD runs but the general trend is similar. In contrast, galaxies evolving in isolation form most of their stellar mass at early times, prior to the first pericentre passage of the merger scenario. All isolated galaxies have $\sim67\%$ of the stellar mass already formed at $t_{\mathrm{lb}}\sim3.23$ Gyr of evolution ($t_{\mathrm{per1}}$) and add only $\sim12\%$ more until $t_{\mathrm{lb}}\sim2.85$ Gyr ($t_{\mathrm{coll}}$).

\begin{table}[ht!]
\caption{Stellar mass fraction formed by each key time of the merger simulation for all adopted DTD models. For comparison, the mass fractions of the corresponding isolated counterparts are evaluated at the same epochs. Mass fractions were computed within a radius of $1.5\,\reff$, encompassing all regions of interest defined in Section~\ref{sec:2.3.2}.}
\label{tab:mass_fractions}
\centering
\renewcommand{\arraystretch}{1.2}
\begin{tabular}{c c c c c c}
\hline\hline
\multirow{2}{*}{Config} & \multirow{2}{*}{DTD} &
\multicolumn{4}{c}{$M_\star/M_{\star,\mathrm{total}}$} \\ \cline{3-6}
 & & $t_{\mathrm{per1}}$ & $t_{\mathrm{apo}}$ &
$t_{\mathrm{per2}}$ & $t_{\mathrm{coll}}$ \\
\hline
\multirow{4}{*}{Merger} & SD    & 0.36 & 0.31 & 0.81 & 0.86 \\
                          & DD      & 0.35 & 0.27 & 0.80 & 0.95 \\
                          & BM & 0.34 & 0.28 & 0.66 & 0.91 \\
                          & PL     & 0.35 & 0.28 & 0.78 & 0.93 \\
\hline
\multirow{4}{*}{Isolated} & SD      & 0.76 & 0.77 & 0.81 & 0.82 \\
                          & DD      & 0.63 & 0.69 & 0.74 & 0.76 \\
                          & BM & 0.67 & 0.74 & 0.77 & 0.82 \\
                          & PL     & 0.63 & 0.68 & 0.73 & 0.76 \\
\hline
\end{tabular}
\end{table}

\subsection{Evolution of chemical abundances}
\label{sec:3.2}

\begin{figure*}
\begin{center}
\includegraphics[width=\textwidth]{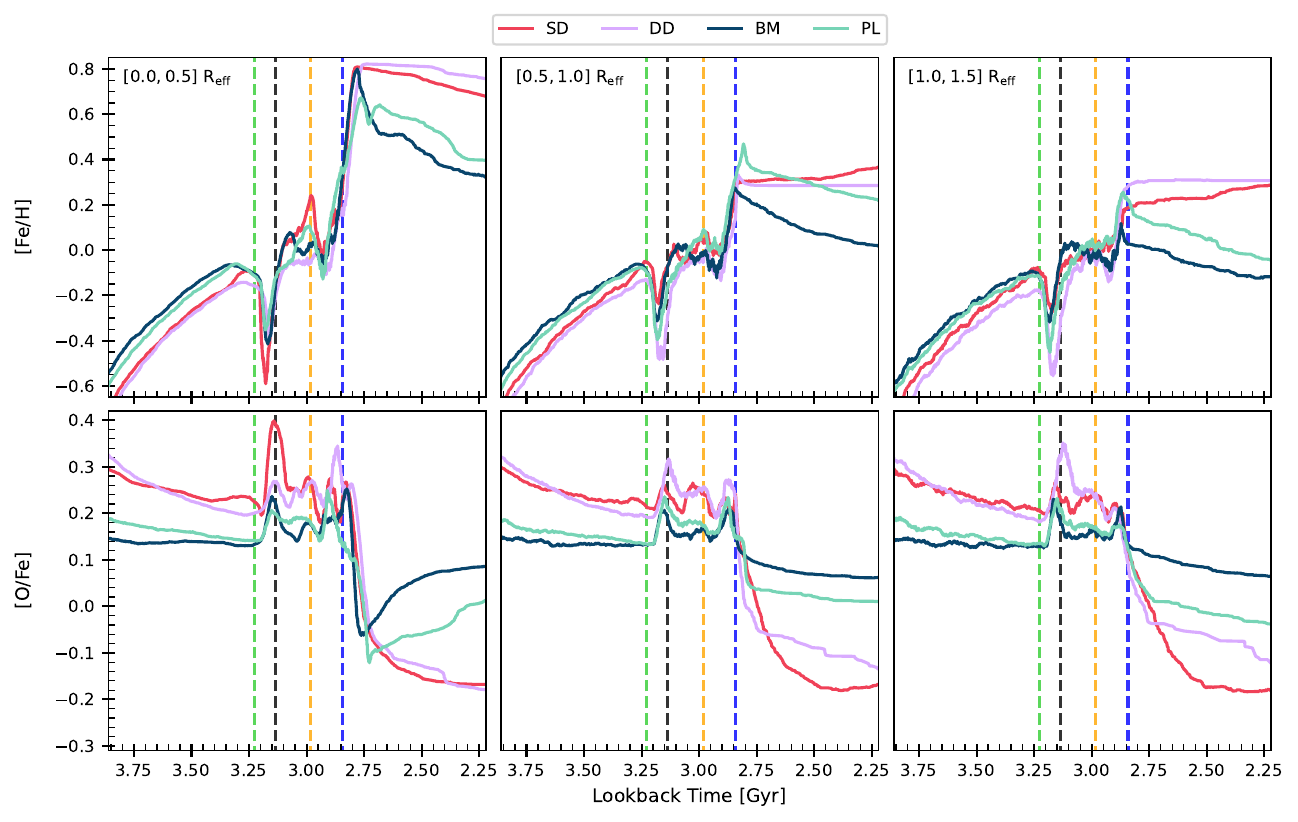}
\caption{Time evolution of [Fe/H] (top row) and [O/Fe] (bottom row) for the simulated merger events. Abundances are shown for stellar populations in the inner (left panel), intermediate (middle panel) and outer (right panel) regions of one of the merging galaxies and for the resulting system after the coalescence (blue dashed line). Merger times are highlighted according to the colour code as in Fig. \ref{fig:mergertimes}.}
\label{fig:amr}
\end{center}
\end{figure*}

In Fig.~\ref{fig:amr}, we display the time-evolution of [Fe/H] (first row) and [O/Fe] (second row) for all simulated merger events in the three radial regions of interest. We can see that, independently of the adopted DTD, chemical abundances are modulated by the interaction and the mergers in a global similar fashion. After the first pericentre, the [Fe/H] decreases in all regions as a result of low metallicity material falling into the regions due to the tidal torques triggered during the interaction \citep[e.g.][]{Perez2011, Sillero2017}. The strength of the metal-poor infall is higher in the central region as expected. At the same time, the ratio [O/Fe] increases, reaching a maximum shortly after the minimum of [Fe/H], as a consequence of the infall of low-metallicity gas which feeds a starburst that injects oxygen on a short time-scale. As we saw in Fig.~\ref{fig:sfh}, between the first and second pericentre there is an increase in SF activity, which reaches a peak between the second pericentre and the collision time. As a consequence, there is a rise in both chemical ratios. This creates a peak of [Fe/H] during the second pericentre. The increase in oxygen with respect to Fe is driven by SNII from recent starbursts, while the rise in iron is attributed to SNIa, resulting from earlier SF activity. In post-collision times, the star formation is fed by material that is heavily enriched by SNIa as can be seen from the high level of [Fe/H] and the low [O/Fe].

While all simulations show a similar overall behaviour, there are differences in the chemical abundances which can be ascribed to the adopted DTD model. Before the merger episode, in Fig.~\ref{fig:amr} it can be seen that the runs with BM and PL DTDs (dark blue and light green lines, respectively) exhibit higher iron abundances than the SD and DD versions (red and pink lines, respectively) due to higher rates of SNIa at early ages. This earlier production of iron makes the decays in the [Fe/H] ratio less sharp in those versions, and therefore the peaks of [O/Fe] are less intense. The version with SD DTD exhibits a higher peak of [O/Fe] at the apocentre and of [Fe/H] at the second pericentre, in the inner region (left panels of both rows in Fig. \ref{fig:amr}). After the merger, the BM and PL DTD runs show a steeper decrease in SNIa feedback and a less steep one for SNII. As a consequence, those models exhibit more prominent decrease in iron and increase in [O/Fe].

\subsection{Chemical loops of the mono-age stellar populations}
\label{sec:3.3}

\begin{figure*}[htbp]
\begin{center}
\includegraphics[width=\textwidth]{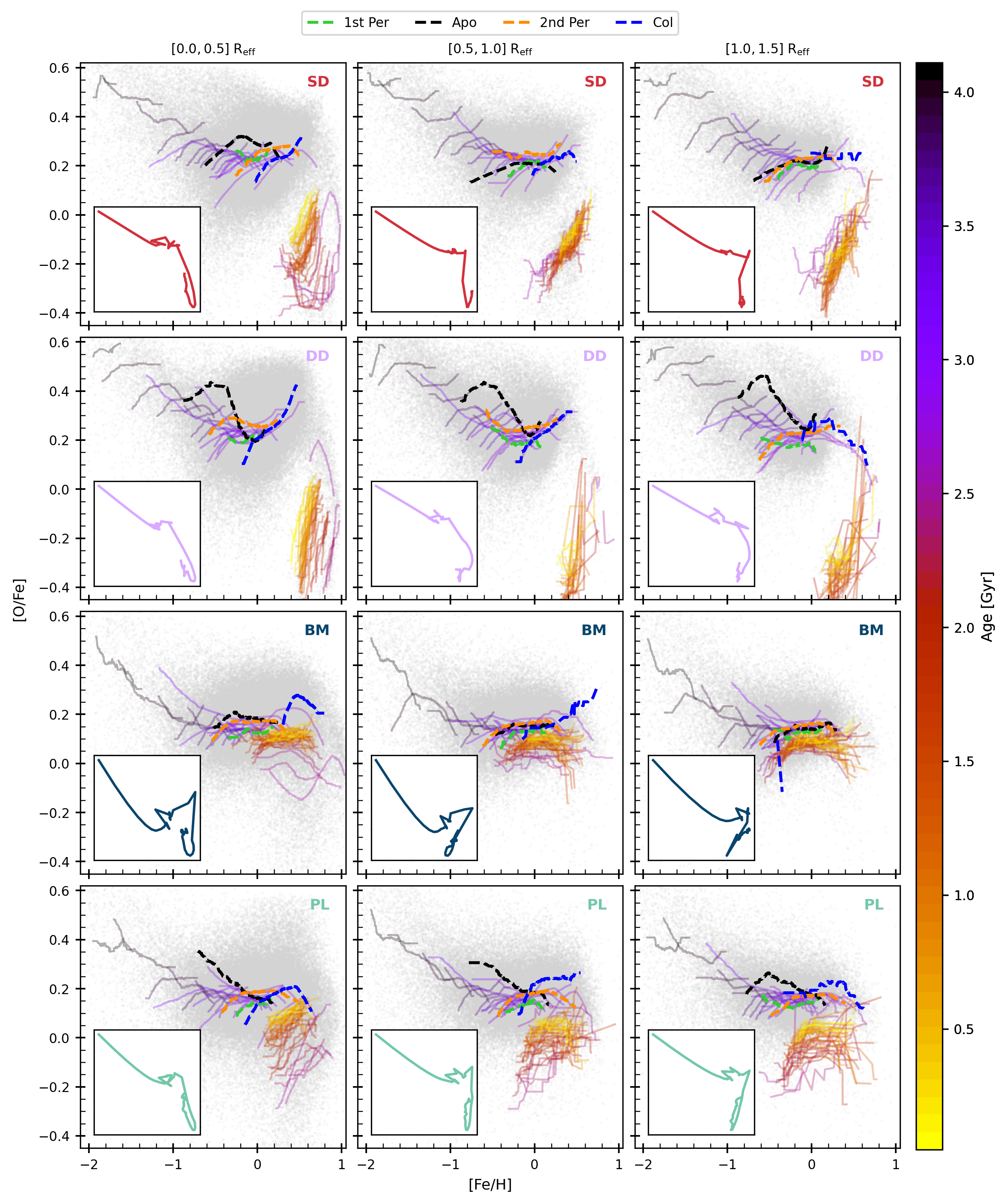}
\caption{Median abundances of mono-age stellar population distribution on the [Fe/H]--[O/Fe] plane, for all DTD versions of our simulated merger event. Each median represents groups of stellar populations formed in chronological intervals of 50 Myr, as shown by the colour bar. Additionally, four medians are highlighted and represents the stellar populations formed during the key merger times: $1^{\rm{st}}$ pericentre (light green, dashed lines), apocentre (black, dashed lines), $2^{\rm{nd}}$ pericentre (orange, dashed lines) and collision (blue, dashed lines). In the inset panels, we show the smoothed chemical evolutionary path generated by calculating the median points of each median chemical track, and connecting them chronologically.}
\label{fig:monoage}
\end{center}
\end{figure*}

In order to disentangle the chemical evolution history during the merger phases, we divided the stellar populations of the resulting galaxy into mono-age stellar populations. Hence, stellar populations are grouped by adopting $50$ Myr age intervals. Thus, for each simulation, and considering the number of available snapshots, we built 60 mono-age groups. We computed the median chemical abundances and traced the temporal chemical evolution of the stellar populations.

In each panel of Fig.~\ref{fig:monoage}, we show the distribution of all medians on the [Fe/H]--[O/Fe] plane for each DTD version, for the inner, intermediate and outer regions (left, centre and right columns, respectively) of the resulting galaxy. Additionally, the medians have been colour-coded based on the age of the stellar populations, with lighter colours representing younger populations and darker shades indicating older ones. Finally, we added four extra medians that represent the stellar populations during the key merger times: $1^{\rm{st}}$ pericentre (light green, dashed line), apocentre (black, dashed line), $2^{\rm{nd}}$ pericentre (orange, dashed line) and collision (blue, dashed line). On the background of each panel, we added a scatter plot with all the stellar particles used to compute the medians for each region. 

The distribution of the medians on the [Fe/H]--[O/Fe] plane shows the specific temporal formation of the superposition of stellar populations formed before and during the merger. As can be seen in Fig.~\ref{fig:monoage}, and in agreement with the previous discussion (Fig. \ref{fig:amr}), older stellar populations are metal-poor and exhibit high [O/Fe] ratio. Then, younger stellar populations become more Fe-rich while the [O/Fe] ratio decreases, generating a diagonal down-to-right shift of the medians as expected. This behaviour is more pronounced in the SD and DD versions, whereas the faster evolution of [O/Fe] in the BM and PL versions results in a narrower range of values, causing the shift to occur predominantly in the direction of increasing [Fe/H]. This behaviour ends around the first pericentre in all versions (dashed green line). Approximately $0.1$ Gyr later, the stellar populations formed around the apocentre (dashed black line) exhibit both lower [Fe/H] and higher [O/Fe], i.e., the medians moved back diagonally up and to the left. After the apocentre, the chemical abundances reach similar values to those of the populations formed during the first pericentre. As a consequence the stellar populations formed in the second pericentre (orange dashed line) have abundances similar to those of the first pericentre. This behaviour, marked by the merger times, causes a characteristic and strong superposition of stellar populations with different ages but similar chemical abundances. Interestingly, for this merger configuration, the collision time agrees with the formation of an iron-enriched population. The stronger peak of iron around the collision time in the versions with SD and DD models (see Fig. \ref{fig:amr}) make the formation of this post-merger population much more separate on the [Fe/H]--[O/Fe] plane compared to BM and PL versions. The high enrichment of [Fe/H] is produced by the already formed stars and the DTD modulation.

The characteristics of the gap between the high and low $\alpha$-enriched stellar populations is set by the different DTD models, but the existence of a gap itself is produced by the merger event. This can be assessed by inspecting the evolution of the corresponding isolated counterparts. As can be seen in Fig.~\ref{fig:monoevol_iso}, their mono-age stellar populations exhibit a markedly different behaviour in the [Fe/H]--[O/Fe] plane. From the oldest to the youngest populations, stars follow a smooth transition from $\alpha$-rich to $\alpha$-low, tracing a well-defined diagonal sequence from the upper left to the lower right of the plane. As in the merger simulations, the SD and DD DTD models produce a steeper chemical evolution, whereas the BM and PL models exhibit a weaker response in [O/Fe], resulting in a flatter evolutionary track. 

To further characterise the chemical distribution of the merger event, we computed the median point in [Fe/H] and [O/Fe] for each group shown in Fig. \ref{fig:monoage}. These points were then connected in chronological order to construct a median chemical evolutionary path in the [Fe/H]--[O/Fe] plane. The resulting two-dimensional trajectory was smoothed by applying a Savitzky--Golay filter independently to the \textit{x} and \textit{y} coordinates, using a window length of $15$ points and a third-order polynomial \citep{Savitzky1964}. The smoothing was applied only before the first pericentric passage and after the end of the collision, while the original median points were retained between these two stages to preserve the detailed chemical evolution throughout the interaction. These paths have been plotted in the inset panels for each main panel of Fig.~\ref{fig:monoage}, coloured according to the DTD version. As can be seen, we find that, regardless of the DTD model adopted, the merger produces a superposition in the time-resolved chemical distribution, creating a characteristic weak loop. Such feature is distinguishable from a different late loop, which can appear due the delayed intermittent star formation activity and gas infall, as reported in previous works \citep[e.g.][]{Calura2009,spitoni2019,Romano2020,Cescutti2022}. Here, we report that the mixing of ISM during the first stages of the merger can also produce a superposition of stellar populations at the same level of [Fe/H] but with different $\alpha$-enrichment and ages, generating the first loop in the chemical evolutionary track.

We verified that in the [Si/Fe]--[Fe/H] plane, the first and second loop behaviour is reproduced with similar features for all DTD versions of the merger simulations. This is expected as Si is also an $\alpha-$element, then the contribution of SNII ejected material still plays an important role in shaping the distribution of stellar populations on the plane. Additionally, we analysed the effect of the AGB contribution on the chemical evolution through carbon abundance (see Fig. \ref{fig:monoage-co}). On the $12+\log$(O/H) -- $\log$(C/O) plane, we found that carbon also trace the merger times as $\alpha-$elements. The stellar populations tend to report more oxygen concentration with time as the C/O ratio also increase. However, after the first pericentre, the stellar populations exhibit lower concentration of both ratios. Then, from the apocentre to the collision times, stellar populations return to the initial evolution, growing in both axes and tracing a tight loop on the plane. Younger stellar populations also trace a final loop. 

With our results, we have confirmed that the adopted DTD models seem to generate two types of general behaviour. The versions with SD and DD models are more chemically reactive to the merger, which generates a more noticeable first superposition, since post-merger stellar population is more chemically different. In contrast, the superposition generated in the versions with BM and PL models is closer with stellar population formed after the collision.

\section{Modelling chemical evolution with \cheap}
\label{sec:4}

 \begin{figure*}
\begin{center}
\includegraphics[width=\textwidth]{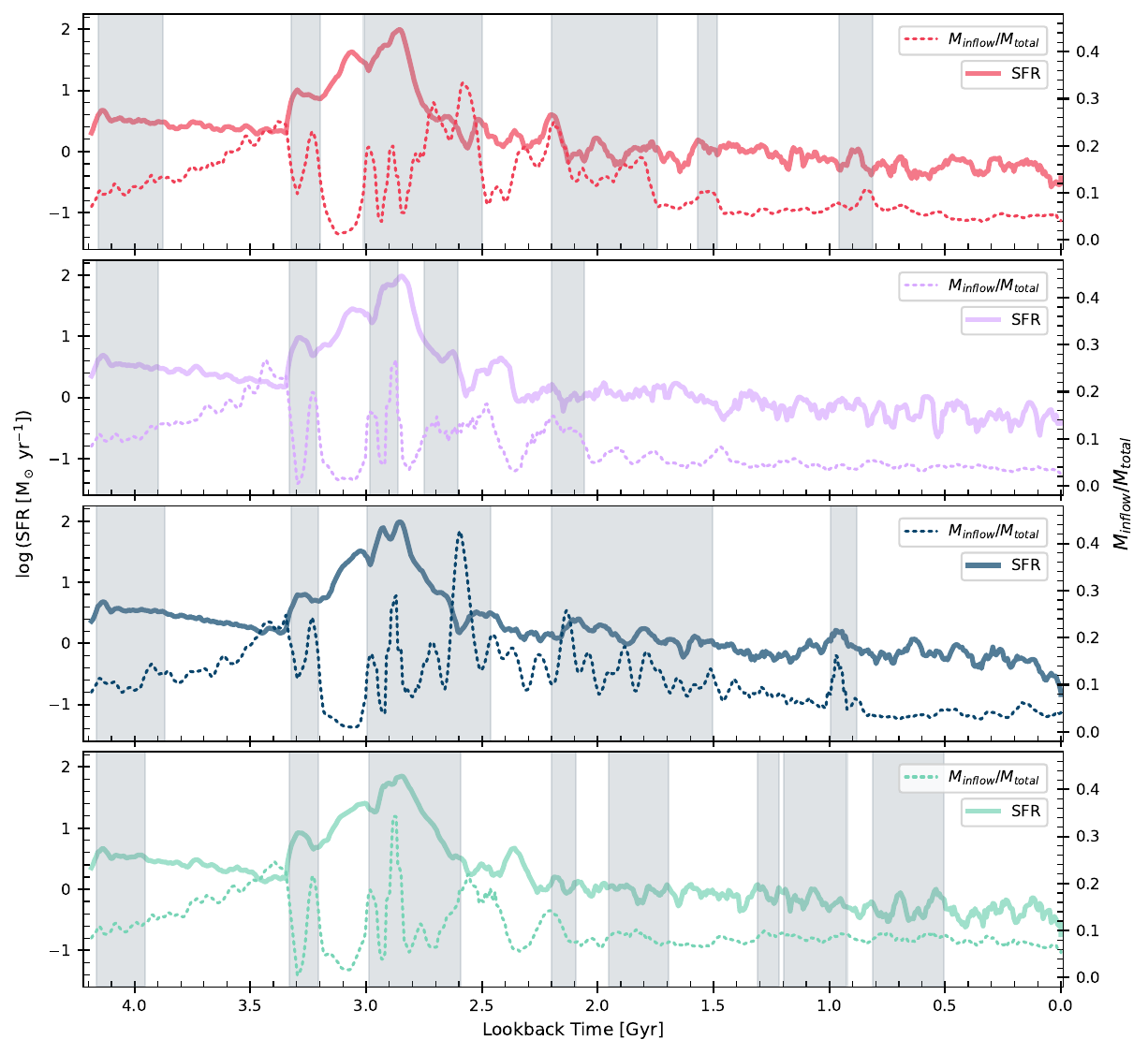}
\caption{Temporal evolution of the SFR (solid lines, left axis) and the inflow mass fraction, $M_\mathrm{inflow}/M_\mathrm{total}$ (dashed lines, right axis), for the inner region ($[0.0,0.5]\reff$) of the merger simulations. From top to bottom, the panels correspond to the SD, DD, BM, and PL DTD models, following the colour scheme adopted in previous figures. The grey shaded areas indicate the inflow episodes identified by a dual threshold criterion with the two plotted variables.}
\label{fig:inflows}
\end{center}
\end{figure*}

\begin{figure*}
\begin{center}
\includegraphics[width=\textwidth]{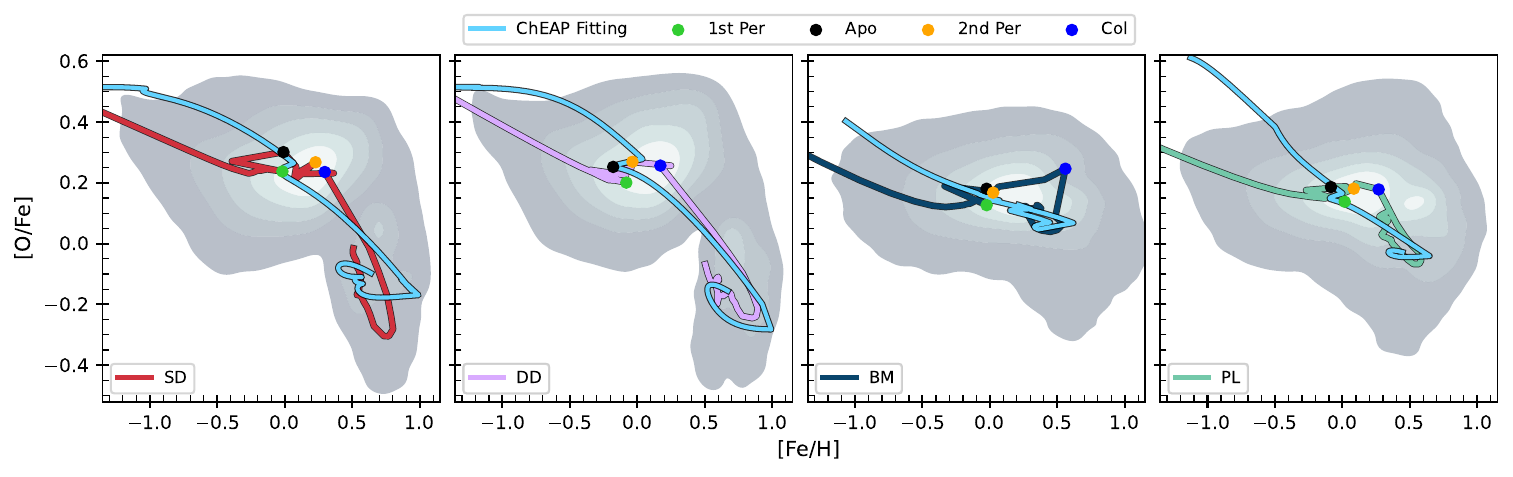}
\caption{Comparison between the chemical paths obtained from the merger simulations (DTD-coloured lines) and those fitted using \cheap~(light blue lines) for the inner region ($[0.0,0.5]\reff$) of our merger simulations. From left to right, the panels correspond to the SD, DD, BM, and PL DTD models. The background contours represent the mass-weighted density distribution of stellar populations in the [Fe/H]--[O/Fe] plane. Green, black, orange, and blue markers indicate the first pericentric passage, apocentric passage, second pericentric passage, and coalescence, respectively.}
\label{fig:palicio}
\end{center}
\end{figure*}

\citetalias{Palicio2023} reported an analytic solution for galactic chemical evolution models that incorporates the delayed chemical contributions by SNIa and allows for infalls and outflows. Their model accommodates various DTDs, such as those we used in this work. 

Applying their model to observational data from the \small{APOGEE DR17} \citep{Abdurrouf2022} survey, \citetalias{Palicio2023} successfully reproduced the bimodal distribution observed in the [$\alpha$/Fe]--[Fe/H] plane. They suggest that the low$-\alpha$ sequence could be explained by a delayed gas infall event. They further applied the model to a Milky Way-like galaxy from the cosmological simulation \textsc{galactica} \citep{Park2021}, using its star formation and gas accretion histories to reconstruct the chemical evolution of the system. The model successfully reproduced the simulated abundance tracks and showed that the observed loops in the [$\alpha$/Fe]--[Fe/H] plane arise naturally from episodes of pristine gas accretion followed by renewed star formation. This showed that their analytical framework can recover the physical origin of complex chemical features in galaxy simulations. In this work, we applied such model to our simulated galaxies to see if the double loop that arises from the merger event could be parametrised.

\citetalias{Palicio2023} described the proposed analytical solution as an assembly of equations describing (i) the instantaneous recycling approximation (IRA), (ii) the DTD model and (iii) the galactic model. To fit our results we computed the parameters requested as input by the \citetalias{Palicio2023} model, besides specifying the adopted DTD. The analytical solution proposed in \citetalias{Palicio2023} was implemented in this work using the public {\sc{python}} package called Chemical Evolution Analytic Package \citep[{\cheap}\footnote{\url{https://bitbucket.org/pedroap/cheap/src/master/}}:][]{Palicio2023}.

The main parameters required by \cheap~are related to the gas infall episodes. In our simulations, each inflow episode was identified using a dual-threshold criterion that simultaneously considers the gas inflow mass fraction and the SFR as functions of time. The gas inflow mass fraction was quantified, at each available snapshot, as the ratio between the newly accreted gas mass within a given region of interest and the total gas mass of that region, $M_{\rm inflow}/M_{\rm total}$. An episode is defined as a contiguous time interval during which both quantities exceed time-dependent thresholds, allowing for short interruptions controlled by a maximum gap parameter. Specifically, in the first $2$ Gyr of the simulation ($t_{\rm{lb}} > 2.2$ Gyr), thresholds of $0.1$ for the inflow mass fraction and $10^{0.5}$ M$_{\odot}$ yr$^-1$ for the SFR were adopted. For intermediate times of $2.2>t_{\rm{lb}}>1.2$ Gyr, the thresholds were relaxed to $0.08$ and $1.0$ M$_{\odot}$ yr$^{-1}$, respectively, while for the end of the simulation ($t_{\rm{lb}}< 1.2$ Gyr) the inflow threshold was kept at $0.08$ and the SFR threshold was further reduced to $10^{-0.5}$ M$_{\odot}$ yr$^-1$. This was done because the global star formation activity of the systems decreases substantially. A gas inflow episode is initiated when both conditions are simultaneously satisfied and is allowed to persist through temporary drops below either threshold, provided that the duration of such interruptions does not exceed a maximum gap of $0.1$ Gyr (20 snapshots). Episodes are only retained if their total duration, measured from the first to the last time both criteria are met, is at least $0.05$ Gyr (10 snapshots). These timescales are adopted as operational criteria to avoid fragmenting individual inflow events due to short-term fluctuations in the simulated quantities, while excluding very short-lived excursions. They are consistent with the tens-to-hundreds of Myr timescales associated with bursty star formation and inflow-related activity found in galaxy-interaction simulations (e.g., \citealt{MihosHernquist1996, Matteo2008, Renaud2014}). Hereafter, we focus our analysis on the central region, while the results for the intermediate and outer regions are presented in the Appendix \ref{ap:2}.

In Fig. \ref{fig:inflows}, we present the temporal evolution of the quantities used to identify inflow episodes, the SFR (solid lines, left axis) and the inflow mass fraction (dashed lines, right axis). Each panel corresponds to the central region of a merger simulation with a different DTD, following the colour scheme adopted in previous figures. The grey shaded areas highlight the inflow episodes identified according to the dual threshold criterion described above. The intrinsic properties of these episodes were used as initial estimates for the parameters of \cheap. To better reproduce the rapid chemical variations associated with the merger and the subsequent smoother evolution, we divided the evolutionary history into two temporal intervals ($0-1.75$ Gyr and $1.75-4.2$ Gyr). For each interval, we optimised the input parameters of \cheap~, which are the returned mass fraction, the star formation efficiency, the SNIa normalisation, and the gas infall parameters by simultaneously fitting the temporal evolution of [Fe/H] and [O/Fe]. During the first interval, greater weight was assigned to periods of rapid chemical variation, while a smoother evolution was favoured during the second interval, retaining the infall parameters previously optimised for the first interval.

In Fig. \ref{fig:palicio}, we show a direct comparison between the chemical paths obtained from our simulations (DTD-coloured lines) and those predicted by \cheap~(light blue lines). Each panel includes a mass-weighted density map of the stellar populations in the chemical plane and four markers indicating the characteristic merger times. Consistent with our results in Fig. \ref{fig:monoage}, these markers trace the morphology of the merger-induced bump. Interestingly, the analytical solution proposed by \citetalias{Palicio2023} and implemented through \cheap~is able to qualitatively reproduce the characteristic double-loop features induced by the major merger at approximately the same locations in the [Fe/H]–[O/Fe] plane, although differences in their morphology and amplitude remain. Moreover, the model captures the dependence of these features on the adopted DTD, particularly the more extended chemical evolution towards lower [O/Fe] values in the SD and DD models compared to the BM and PL models.

However, recovering these chemical features required optimising the model parameters rather than directly adopting the intrinsic values derived from the simulations. This suggests that, although the analytical framework captures the main chemical signatures of merger-induced gas inflows and the associated star formation activity, its simplified description of these processes may not fully account for the complex interplay between gas accretion, outflows, and chemical enrichment during galaxy interactions. Furthermore, the need for independent sets of parameters over the two temporal intervals highlights the limitations of assuming constant evolutionary parameters throughout the merger. Further investigation is therefore needed to develop an analytical prescription capable of quantitatively predicting these chemical features from the intrinsic physical properties of interacting galaxies, rather than recovering them through parameter optimisation.

\section{Discussion}
\label{sec:5}

The double-loop chemical signature identified in this work is rooted in a double-starburst dynamical pattern that has long been previously reported in cosmological simulations of hierarchical galaxy assembly. Using cosmological simulations, \citet{Tissera2002} showed that merging gas-rich discs can experience two distinct episodes of enhanced star formation: an early one during the orbital decay phase, driven by tidal gas inflows as the satellite approaches, and a later one triggered by the collision of the baryonic cores themselves. This two-stage triggering is precisely the dynamical sequence we recover here: an interaction-phase starburst around the first passage, and a second more intense starburst at coalescence (Fig. \ref{fig:sfh}, Table~\ref{tab:mass_fractions}). Our results show that the same two-stage gas inflow that drives the double starburst also imprints a double chemical signature, composed of a bump or a weak loop during the interaction phase and a loop after coalescence, in the [Fe/H]--[O/Fe] plane. The particular characteristics of starbursts should depend on the interacting galaxy features and orbital parameters \citep{Cox2008}. 

The double-loop signature identified here in pre-prepared merger simulations is also consistent with, and provides dynamical support for results obtained independently through one-zone analytical chemical evolution models of the Milky Way disc. Building on the classical two-infall model of \citet{Chiappini1997}, \citet{spitoni2019} showed that a revised two-infall scenario, with a delay of $\sim$4.3~Gyr between the two accretion episodes, naturally produces a loop in the [$\alpha$/Fe]--[Fe/H] plane, with the metallicity at which the loop begins to decrease as the delay between infall episodes is shortened. Subsequent Bayesian analyses of this framework confirmed the delayed-infall solution \citep{Spitoni2020} and extended it to a multi-zone treatment of \small{APOGEE DR16} data \citep{Spitoni2021}, while showing that the loop can be partially hidden by observational uncertainties in age and metallicity. Independent observational support for a gap-and-resumption in gas accretion comes from \citet{Nissen2020}, who found two distinct age-abundance sequences in high-precision abundances of solar-type stars, consistent with two discrete episodes of gas accretion separated by a quiescent period. \citet{Vincenzo2019} further linked the delayed second infall directly to the accretion of Gaia-Enceladus/Sausage, modelling its chemical evolution and predicting the properties of the merger responsible for diluting the metallicity of the Galactic disc $\sim$10~Gyr ago \citep[see also][]{bignone2019}. Our simulations place this analytically inferred loop mechanism on a fully time-resolved, dynamical scenario: we resolve the merger orbit, gas stripping, and star formation self consistently, and find that the loop-inducing dilution is a direct consequence of a major merger event itself, with its amplitude and separation from the earlier interaction-phase bump modulated by the adopted SNIa DTD. This agreement between independent approaches, one-zone analytical models tuned to reproduce Milky Way abundances and hydrodynamical simulations of a generic major merger, strengthens the case that the loop feature is a genuine, physically robust fingerprint of merger-driven gas dilution.

Recently, \citet{escala2026} combined HST-based star formation histories with APOGEE stellar abundances to model the chemical evolution of the interacting Magellanic Clouds. When the observed SFHs are imposed, their one-zone models develop loops in the [Mg/Fe]--[Fe/H] plane driven by the infall of pristine gas, with decreases of $\sim 0.1$--$0.3$~dex in [Fe/H]. However, the authors favour a scenario in which starbursts are driven by an enhancement of the star formation efficiency, since the observed age--metallicity relations do not exhibit a strong non-monotonic behaviour. In our simulations, tidally induced inflows of metal-poor gas fuel starbursts, naturally coupling metallicity dilution and enhanced SF activity rather than treating them as alternative mechanisms. Interestingly, the LMC--SMC system, which has not yet coalesced, is qualitatively analogous to the interaction phase during which the first chemical loop develops in our simulations. Furthermore, the authors suggest that the nearly uniform starburst properties across the LMC disc could result from either a global enhancement of SF activity or efficient stellar radial migration, illustrating the difficulty of disentangling interaction-driven chemical signatures from the effects of radial migration discussed above.

An important observational implication follows from the existence of these merger-induced chemical loops. A common strategy for identifying radially migrated stars relies on comparing the present day [Fe/H] of a star to the value expected at its current position and age from an assumed, monotonic age--metallicity relation (AMR) for the disc. Stars that are anomalously metal-rich or metal-poor for their radius and age could be flagged as migrators from the inner or outer disc, respectively \citep{Wielen1996, Sellwood2002, Roskar2008a}. This approach implicitly assumes that, at a fixed radius, [Fe/H] decreases monotonically with age, so that any given combination of metallicity and age corresponds to a unique birth radius \citep{Minchev2013, Minchev2018}. Our results show that this assumption breaks down during and after a major merger, at least. The superposition of mono-age stellar populations that generate the interaction-phase and merger-phase loops (Sect.~\ref{sec:3.3}) means that stars of markedly different ages can share the same [Fe/H]--[O/Fe] combination, and conversely that stars of similar age formed only $\sim$0.1--0.2~Gyr apart can exhibit substantially different abundances. In this regime, an age--metallicity pair no longer provides a unique constraint on the birth radius of a star. An apparent metallicity offset from the expected relation at a given age and present-day position may reflect interaction-driven chemical dilution or re-enrichment rather than radial migration. This introduces a degeneracy that is conceptually analogous to the distinction, already recognised in the migration literature, between "blurring" (reversible epicyclic excursions) and "churning" (genuine irreversible changes in angular momentum) \citep{Sellwood2002, Schonrich2009}. However, the ambiguity identified here arises from the chemical evolution of the system itself, prior to any consideration of orbital dynamics. Breaking this degeneracy requires evidence independent of the metallicity--age--position relation. Asteroseismic ages, which provide age estimates largely independent of the chemical evolution models used to infer birth radii, offer one such constraint \citep{Casagrande2011, Anders2017, Silva2018,dantas2025}, depending on observational uncertainties. Angular momentum and guiding-radius diagnostics derived from the full six-dimensional phase-space information provide dynamical probes of radial migration \citep{Frankel2018, Feuillet2019}. Combining chemical clocks, such as [C/N], with independent age estimates has also been used to constrain the AMR while mitigating this circularity \citep{Ness2016, Casali2019}. Within the current cosmological paradigm, in which galaxy interactions and mergers are expected to play a significant role in galaxy evolution, the Milky Way event associated with \textit{Gaia}-Enceladus/Sausage provides a relevant example \citep{Helmi2018, Belokurov2018, Vincenzo2019}. The underlying AMR should therefore not be assumed to be monotonic without independent verification, as interaction-driven dilution and re-enrichment can produce loops that locally mimic or obscure genuine signatures of radial migration. However, the identification of past merger events is not always evident from present-day observables alone, so caution should be exercised when interpreting migration signatures based solely on chemical abundance indicators.

\section{Conclusions}
\label{sec:conclusions}

We have investigated the chemical evolution of stellar populations in eight pre-prepared, non-cosmological \texttt{P-Gadget3} simulations, comparing an isolated disc galaxy with an equal-mass, co-planar, co-rotating major merger, each evolved under four SNIa DTD prescriptions (SD, DD, BM, and PL). By tracing mono-age stellar populations on the [Fe/H]--[O/Fe] plane, we identify a merger-specific chemical fingerprint that is absent in the isolated counterpart, where stellar populations instead trace a smooth, monotonic $\alpha$-to-Fe sequence from old to young ages.

The merger-driven chemical evolution is characterised by the emergence of two distinct loops in the [Fe/H]--[O/Fe] (and, equivalently, [Si/Fe]--[Fe/H]) plane, each tied to a different dynamical phase of the encounter:
\begin{itemize}
\item[(i)] A first loop develops during the interaction phase, prior to and around the first pericentric passage. It results from the metal-poor gas infall triggered by tidal torques, which dilutes the central [Fe/H] and drives a subsequent [O/Fe] enhancement as the accreted gas fuels a fast, SNII-dominated starburst. This produces a superposition of stellar populations of different ages sharing similar chemical abundances, i.e., a bump in the evolutionary track.

\item[(ii)] A second, distinguishable loop forms later, during and after coalescence, once intermittent star formation and residual gas infall episodes act on gas already enriched by earlier SNIa activity. This post-merger loop reflects the renewed dilution--enrichment cycle acting on a higher metallicity baseline and is systematically less separated from the bump for the BM and PL DTDs, and more clearly resolved for the SD and DD models, owing to their more dynamic [O/Fe] response.
\end{itemize}

The amplitude and separation of both loops depend systematically on the adopted SNIa DTD: the SD and DD models, with their more gradual iron release, produce a more dynamic $\alpha$-element evolution and a clearer separation between the interaction-phase and post merger-phase loops, while the BM and PL models, which release iron more promptly, yield a weaker chemical response and a partial suppression of this bimodality. This behaviour is consistent across the inner, intermediate, and outer regions probed ($[0.0,0.5]$, $[0.5,1.0]$, and $[1.0,1.5]\,R_{\rm eff}$), and is mirrored in the carbon abundance evolution traced on the plane $12+\log(\mathrm{O/H})$ vs. $\log(\mathrm{C/O})$.

Finally, we tested the analytical DTD-dependent model of \citetalias{Palicio2023}, implemented via the \cheap~package, against our simulated abundance tracks. The model qualitatively reproduces the double-loop structure induced by the merger, supporting the interpretation that both loops originate from discrete, infall-driven dilution--enrichment episodes rather than from numerical artefacts of the simulation. This establishes the double loop pattern as a promising fossil signature for identifying past major merger events from present day stellar abundance distributions, while also underscoring its sensitivity to the still poorly constrained SNIa DTD.

\begin{acknowledgements}
        PBT acknowledges partial funding by Fondecyt-ANID 1240465/2024. ES acknowledges funding by Fondecyt-ANID Postdoctoral 2024 Project N°3240644. We acknowledge support from ANID BASAL project FB210003. We acknowledge support from the European Research Executive Agency HORIZON-MSCA-2021-SE-01 Research and Innovation programme under the Marie Skłodowska-Curie grant agreement number 101086388 (LACEGAL). This project used the Ladgerda Cluster (Fondecyt 1200703/2020 hosted at the Institute for Astrophysics, Chile) and Geryon 3 Cluster (ANID Basal Project FB210003).
        
\end{acknowledgements}

\section*{Data availability}
The data used to produce the figures presented in this article are available from the corresponding author upon reasonable request. The full numerical simulation data are not publicly available.

%
\bibliographystyle{aa} 
\bibliography{Bibliography} %


\begin{appendix}

\section{Chemical evolution}

\begin{figure*}[t!]
\begin{center}
\includegraphics[width = \textwidth]{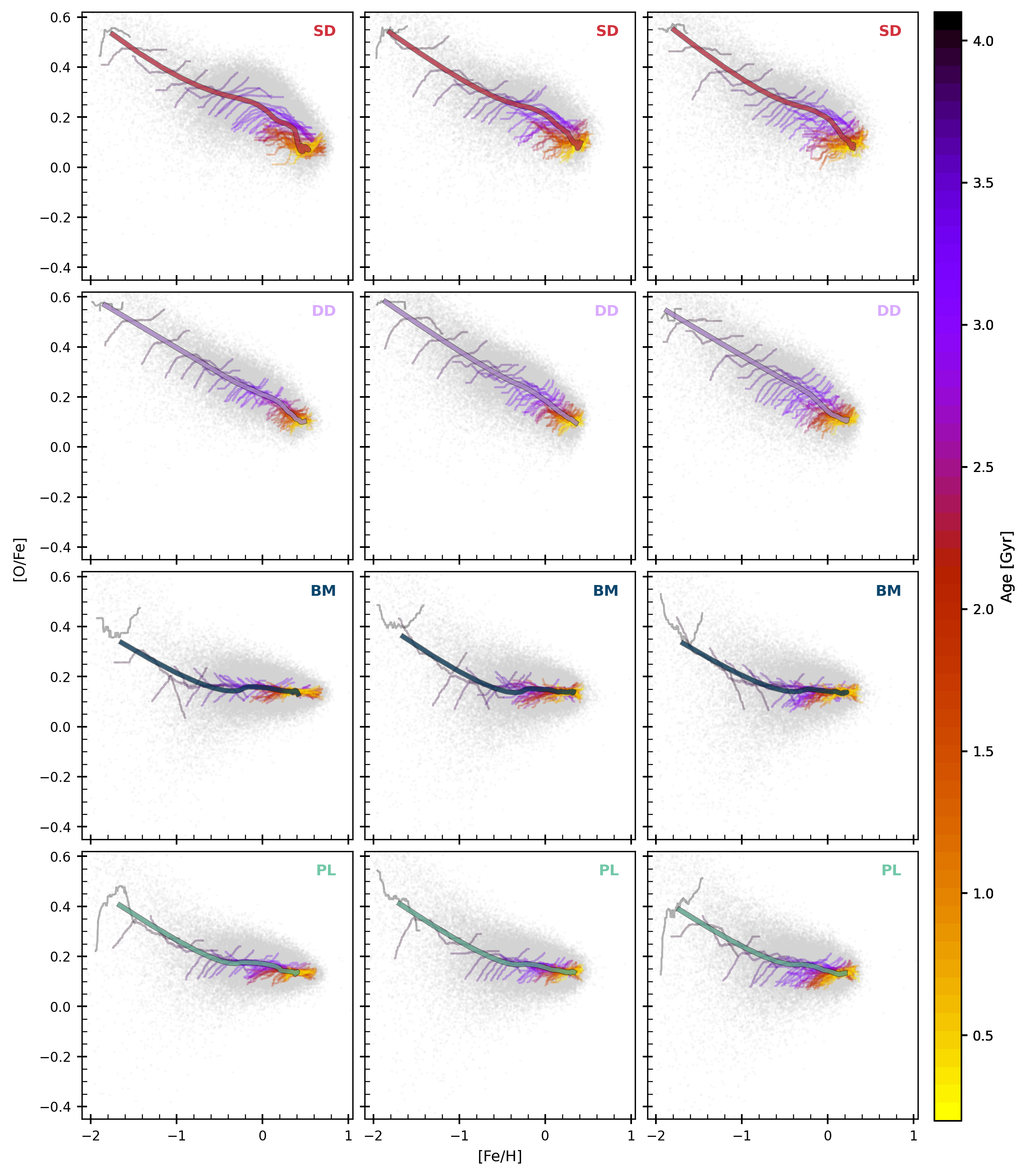}
\caption{Mono-age stellar population distribution on the [Fe/H] -- [O/Fe] plane, for all DTD versions of our simulated isolated galaxy. Each median represents groups of stellar populations formed in chronological intervals of 50 Myr, as shown in the colour bar.}
\label{fig:monoevol_iso}
\end{center}
\end{figure*}

In Fig. \ref{fig:monoevol_iso}, we present the distribution of mono-age stellar populations in the [Fe/H]--[O/Fe] plane for the isolated counterparts of our merger simulations, adopting the same radial intervals and DTD models as in Fig. \ref{fig:monoage}. In contrast to the merger simulations, the stellar populations follow a smooth chemical evolution from old, metal-poor and $\alpha$-enhanced populations towards younger, iron-enriched populations with lower [O/Fe] ratios. Although the adopted DTD modulates the extent of the chemical evolution, particularly along the [O/Fe] axis, none of the isolated counterparts exhibits the characteristic loops identified in the merger simulations. This comparison reinforces the interaction-driven origin of these chemical features.

\begin{figure*}[t!]
\begin{center}
\includegraphics[width = \textwidth]{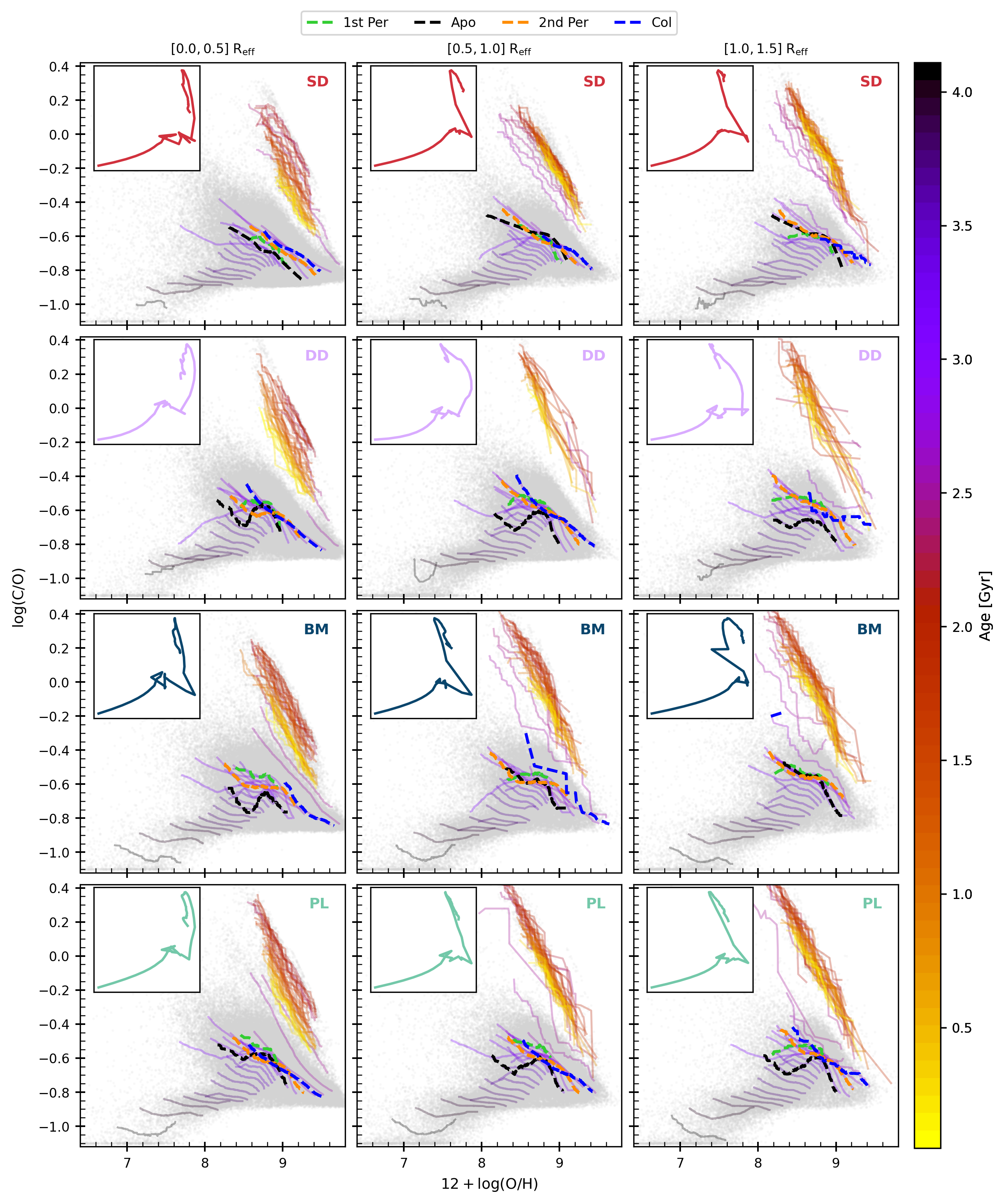}
\caption{Median abundances of mono-age stellar population distribution on the $12+\log(\mathrm{O/H})$ -- $\log(\mathrm{C/O})$ plane, for all DTD versions of our simulated merger event. Each median represents groups of stellar populations formed in chronological intervals of 50 Myr, as shown by the colour bar. Additionally, the four key medians are highlighted, representing the stellar populations formed during the key merger times and colour coded as in Fig. \ref{fig:monoage}. In the inset panels, we show the smoothed chemical evolutionary path generated by calculating the median points of each median chemical track, and connecting them chronologically.}
\label{fig:monoage-co}
\end{center}
\end{figure*}

In Fig. \ref{fig:monoage-co}, we extend our analysis to the $12 + \log$(O/H)-- $\log$(C/O) plane to assess the chemical signatures of the merger using elements with different enrichment timescales, including the contribution from AGB stars. Similarly to the evolution in the [Fe/H]--[O/Fe] plane, the stellar populations exhibit a reversal of their chemical evolution after the first pericentric passage, followed by a recovery towards higher oxygen abundances and C/O ratios. This behaviour generates a characteristic loop associated with the interaction phase, followed by a second loop at later times. These results suggest that merger-induced chemical signatures are also present through elements sensitive to the delayed chemical contribution of AGB stars.

\section{\cheap~ fitting in the intermediate and outer galactic regions}
\label{ap:2}

\begin{figure*}[t!]
\begin{center}
\includegraphics[width = \textwidth]{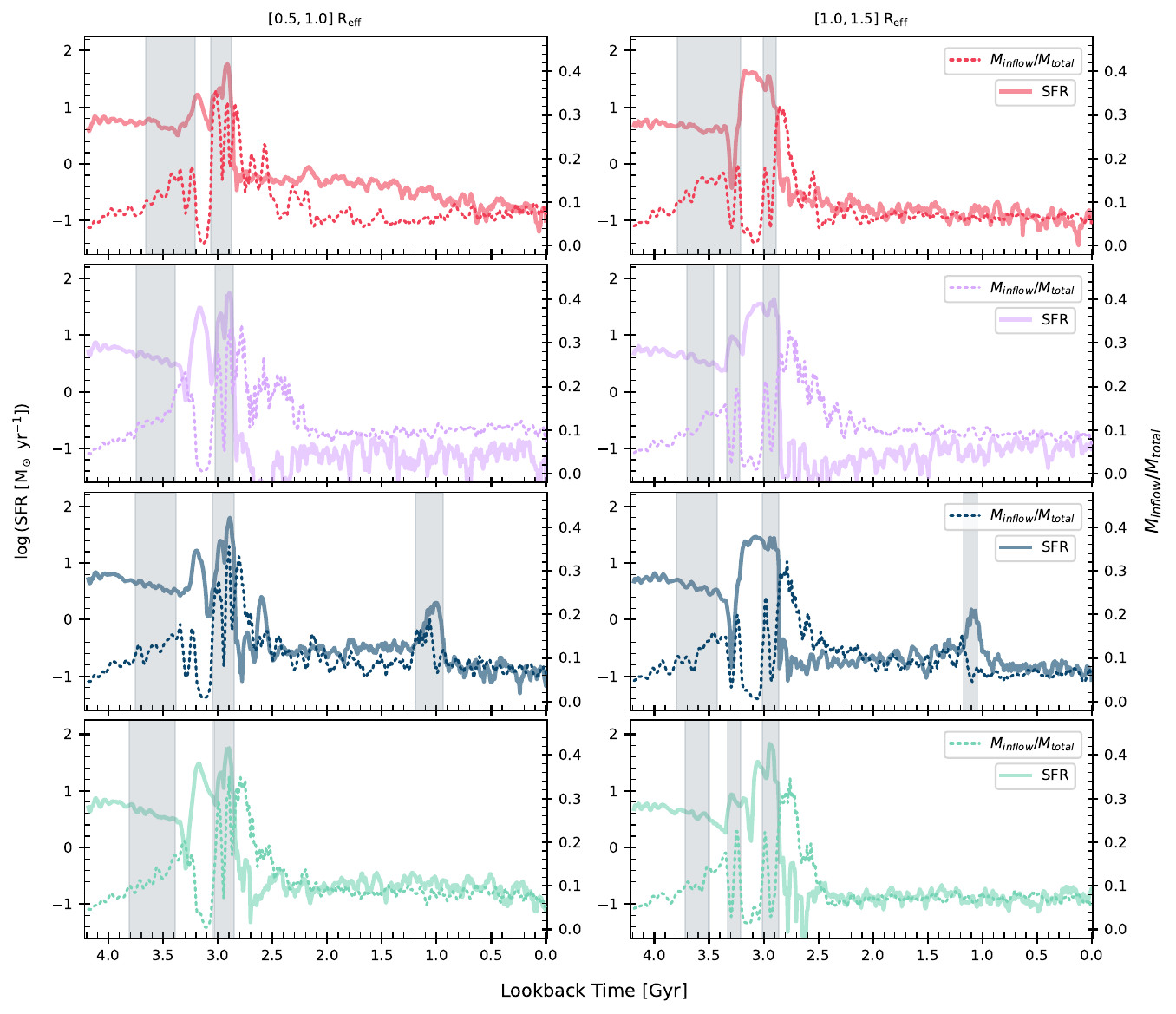}
\caption{Temporal evolution of the SFR (solid lines, left axis) and the inflow mass fraction, $M_\mathrm{inflow}/M_\mathrm{total}$ (dashed lines, right axis), for the intermediate ($[0.5,1.0]\reff$, left column) and outer ($[1.0,1.5]\reff$, right column) regions of the merger simulations. From top to bottom, the panels correspond to the SD, DD, BM, and PL DTD models, following the colour scheme adopted throughout this work. The grey shaded areas indicate the inflow episodes identified according to the dual threshold criterion described in Section \ref{sec:4}.}
\label{fig:inflows_int_out}
\end{center}
\end{figure*}

\begin{figure*}
\begin{center}
\includegraphics[width=\textwidth]{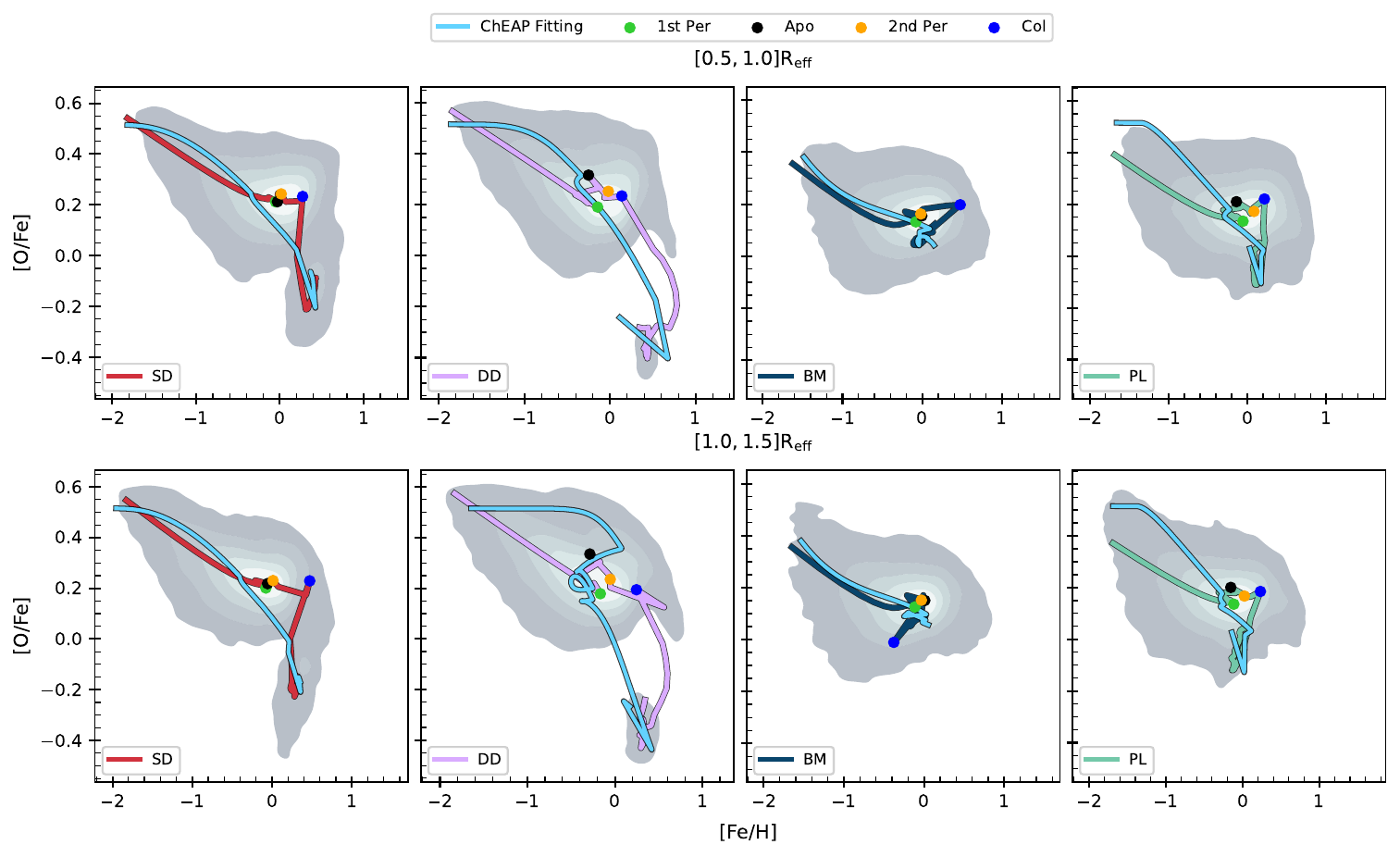}
\caption{Comparison between the chemical paths obtained from the merger simulations (DTD-coloured lines) and those fitted using \cheap~(light blue lines) for the intermediate ($[0.5,1.0]\reff$, top panels) and outer ($[1.0,1.5]\reff$, bottom panels) regions. From left to right, the panels correspond to the SD, DD, BM, and PL DTD models. The background contours represent the mass-weighted density distribution of stellar populations in the [Fe/H]--[O/Fe] plane. Green, black, orange, and blue markers indicate the first pericentric passage, apocentric passage, second pericentric passage, and coalescence, respectively.}
\label{fig:palicio_ap}
\end{center}
\end{figure*}

In Figs. \ref{fig:inflows_int_out} and \ref{fig:palicio_ap}, we extend the analysis presented for the central region to the intermediate and outer regions of the merger simulations. In both regions, the most prominent inflow episodes are concentrated around the interaction period, accompanied by strong variations in the SFR. After coalescence, both quantities generally decrease, with the exception of the BM model, which exhibits an additional episode of enhanced star formation and gas inflow at $t_{lb} \sim1$ Gyr. In contrast to the central region, the merger-induced chemical features become less pronounced and occupy a narrower range of [Fe/H], particularly in the outermost region. Nevertheless, the dependence on the adopted DTD remains evident, with the SD and DD models exhibiting larger variations in [O/Fe] than the BM and PL models. The analytical solutions obtained with \cheap~recover the overall chemical evolution and the approximate location of the merger-induced features, although discrepancies in their morphology and extent persist. In particular, the model struggles to reproduce the sharp chemical transitions associated with the different stages of the interaction.

\end{appendix}
\end{document}